\documentclass[twocolumn]{aastex701}
\providecommand{\uat}[2]{#1}
\graphicspath{{figures/}{../figures/lightcurve/}{../figures/spectra/}%
              {../figures/sed/}{../figures/comparison/}}

\newcommand{\obj}{AT 2026lck}

\begin{document}

\title{\obj: A New Galactic Recurrent Nova}

\author[0000-0002-7197-9004]{Danielle Frostig}
\affil{Center for Astrophysics \textbar{} Harvard \& Smithsonian, 60 Garden Street, Cambridge, MA 02138-1516, USA}
\email{danielle.frostig@cfa.harvard.edu}

\author[0000-0003-2758-159X]{Viraj R. Karambelkar}
\altaffiliation{NASA Hubble Fellow}
\affil{Department of Astronomy and Columbia Astrophysics Laboratory, Columbia University, 550 W 120th St. MC 5246, New York, NY 10027, USA}
\email{}

\author[0000-0002-8989-0542]{Kishalay De}
\affil{Department of Astronomy and Columbia Astrophysics Laboratory, Columbia University, 550 W 120th St. MC 5246, New York, NY 10027, USA}
\affil{Center for Computational Astrophysics, Flatiron Institute, 162 5th Ave., New York, NY 10010, USA}
\email{}

\author[0009-0001-4683-388X]{Tanishk Mohan}
\affiliation{Department of Physics, Indian Institute of Technology Bombay, Powai, Mumbai 400076, India}
\email{}

\author[0000-0002-8400-3705]{Laura Chomiuk}
\affil{Center for Data Intensive and Time Domain Astronomy, Department of Physics and Astronomy, Michigan State University, East Lansing, MI 48824, USA}
\email{}

\author[0000-0002-8804-3501]{Yuyang Chen}
\affil{Center for Astrophysics \textbar{} Harvard \& Smithsonian, 60 Garden Street, Cambridge, MA 02138-1516, USA}
\email{}

\author[0000-0002-7937-6371]{Yize Dong}
\affiliation{Center for Astrophysics \textbar{} Harvard \& Smithsonian, 60 Garden Street, Cambridge, MA 02138-1516, USA}
\affiliation{The NSF AI Institute for Artificial Intelligence and Fundamental Interactions, USA}
\email{}

\author[0000-0002-0840-6940]{S.~Karthik~Yadavalli}
\affil{Center for Astrophysics \textbar{} Harvard \& Smithsonian, 60 Garden Street, Cambridge, MA 02138-1516, USA}
\email{}

\author[0000-0001-6331-112X]{Geoffrey Mo}
\affil{Department of Astronomy, California Institute of Technology, Pasadena, CA, USA}
\affil{The Observatories of the Carnegie Institution for Science, Pasadena, CA, USA}
\email{}

\author[orcid=0000-0003-2434-0387]{Robert Stein}
\email{robert.stein@dzastro.de}
\affiliation{Deutsches Zentrum f\"{u}r Astrophysik, Postplatz 1, 02826, G\"{o}rlitz, Germany}
\email{}

\author[]{Salma Ibrahim}
\affil{Department of Astronomy and Columbia Astrophysics Laboratory, Columbia University, 550 W 120th St. MC 5246, New York, NY 10027, USA}
\email{}

\author[0000-0002-7226-836X]{Kevin Burdge}
\affiliation{MIT-Kavli Institute for Astrophysics and Space Research, 77 Massachusetts Ave., Cambridge, MA 02139, USA}
\email{}

\author[]{F.-J. Hambsch}
\affiliation{Vereniging Voor Sterrenkunde (VVS), Zeeweg 96, 8200 Brugge, Belgium}
\affiliation{Bundesdeutsche Arbeitsgemeinschaft für Veränderliche Sterne (BAV), Munsterdamm 90, 12169 Berlin, Germany }
\affiliation{Groupe Européen d’Observations Stellaires (GEOS), 23 Parc de Levesville, 28300 Bailleau l’Evêque, France}
\email{hambsch@telenet.be}

\author[0000-0002-5619-4938]{Mansi M. Kasliwal}
\affiliation{Cahill Center for Astrophysics, California Institute of Technology, Pasadena, CA 91125, USA}
\email{mansi@astro.caltech.edu}
\email{}

\author[0000-0002-4585-9981]{Nathan P. Lourie}
\affiliation{MIT-Kavli Institute for Astrophysics and Space Research, 77 Massachusetts Ave., Cambridge, MA 02139, USA}
\email{}

\author[0000-0002-4793-5212]{Gustav Pettersson}
\affiliation{MIT-Kavli Institute for Astrophysics and Space Research, 77 Massachusetts Ave., Cambridge, MA 02139, USA}
\email{}

\author[0000-0003-1227-3738]{Josiah Purdum}
\affil{Caltech Optical Observatories, California Institute of Technology, Pasadena, CA 91125, USA}
\email{jpurdum@caltech.edu}

\author[0000-0003-2666-4430]{David Schiminovich}
\affil{Department of Astronomy and Columbia Astrophysics Laboratory, Columbia University, 550 W 120th St. MC 5246, New York, NY 10027, USA}
\email{}

\author[0000-0003-3769-9559]{Robert A. Simcoe}
\affiliation{MIT-Kavli Institute for Astrophysics and Space Research, 77 Massachusetts Ave., Cambridge, MA 02139, USA}
\email{}

\author[]{Meghna Sitaram}
\affil{Department of Astronomy and Columbia Astrophysics Laboratory, Columbia University, 550 W 120th St. MC 5246, New York, NY 10027, USA}
\email{}

\author[]{Ming to Suen}
\affil{Department of Astronomy and Columbia Astrophysics Laboratory, Columbia University, 550 W 120th St. MC 5246, New York, NY 10027, USA}
\email{}

\author[0000-0002-5814-4061]{V. Ashley Villar}
\affiliation{Center for Astrophysics \textbar{} Harvard \& Smithsonian, 60 Garden Street, Cambridge, MA 02138-1516, USA}
\affiliation{The NSF AI Institute for Artificial Intelligence and Fundamental Interactions, USA}
\email{}

\begin{abstract}

We present the discovery of \obj, a new Galactic recurrent nova with eruptions in 2026 and 2017, and the first discovered solely in modern time-domain surveys. \obj\ is the eleventh observationally confirmed Galactic recurrent nova and the most extinguished, with $E(B-V) \approx 2$, but extinction and gaps in coverage likely hide more. We found the 2026 eruption in a search for large-amplitude Galactic outbursts in Zwicky Transient Facility data and classified it as a nova with spectroscopy. The 2026 eruption brightened by $\sim$7\,mag to $r = 13.6$ and declined by three magnitudes in 53\,d, slow for a recurrent nova. Its spectra show P~Cygni profiles and emission extending to $\sim$2200\,km\,s$^{-1}$. Archival ASAS-SN, ATLAS, NEOWISE, and Gaia data record the decline of a 2017 eruption that closely matches the 2026 event. The two eruptions give a 9.3-yr recurrence time, one of the shortest known for Galactic recurrent novae. At the estimated distance of 4--14\,kpc, \obj\ in quiescence is fainter in the near-infrared than recurrent novae with red-giant companions. Its quiescent photometry fits either a subgiant or lower red-giant-branch companion with an accretion disk, or a single warmer source that may be a luminous accretion disk, as in T~Pyx. Distinguishing between them requires observations in confirmed quiescence. Continued time-domain surveys should find more systems like \obj, which may erupt again around 2035.

\end{abstract}


\section{Introduction}
\label{sec:intro}
\setcounter{footnote}{0}

All novae are expected to recur, some within a few years \citep{yaron2005,chomiuk2021}, meaning many recurrent novae in the Milky Way are likely missed. Previously, only ten of the $\sim$400 known Galactic novae were confirmed recurrent novae and all ten were first discovered visually or on photographic plates \citep{schaefer2010,pagnotta2014}. \citet{pagnotta2014} estimate that roughly a quarter of cataloged Galactic classical novae have recurrence times shorter than a century, despite having only one recorded eruption. Eruptions can be missed if they are faint or occur during coverage gaps. Galactic extinction also limits optical searches for novae generally, which find only $\sim$10 Galactic novae per year \citep{kawash2021}, out
of an estimated 26--46 per year \citep{de2021,kawash2022}. The known Galactic systems recur every 10 to 80 years, with only one established system, U Sco, that consistently recurring within a decade \citep{schaefer2010}. In contrast, in M31 half of the 20 known recurrent novae recur more often than U Sco \citep{shafter2026}, suggesting that more Galactic systems with short recurrence times remain to be found.

These missing systems are the most extreme nova binaries. In a nova, a white dwarf accretes material from a companion until thermonuclear runaway ignites in the accreted layer and drives mass ejection \citep{chomiuk2021}. Repeating this process on timescales of years to decades generally requires both a massive white dwarf and a high accretion rate \citep{yaron2005}. These conditions make recurrent novae useful for studying accretion and repeated thermonuclear burning, as well as possible pathways to Type Ia supernovae \citep{shara2018,hillman2016}. 

Modern time-domain surveys now provide an opportunity to expand the known sample. The combined archives of optical surveys such as the Zwicky Transient Facility (ZTF; \citealt{bellm2019}), the Asteroid Terrestrial-impact Last Alert System (ATLAS; \citealt{tonry2018}), and the All-Sky Automated Survey for Supernovae (ASAS-SN; \citealt{shappee2014}) span more than a decade, long enough to capture repeated eruptions from systems that recur within about ten years. However, optical surveys have limited sensitivity in regions of heavy foreground extinction in the Galactic plane. Infrared surveys, including the Wide-field Infrared Survey Explorer (WISE; \citealt{wright2010}) and its NEOWISE extension \citep{mainzer2014}, the VISTA Variables in the V\'ia L\'actea survey (VVV; \citealt{minniti2010}), and Palomar Gattini-IR (PGIR; \citealt{moore2019,gattini}), extend these searches into obscured regions. Together, these archives allow searches for earlier eruptions at the positions of newly discovered novae.

In this paper, we present \obj, a new Galactic recurrent nova and the first discovered solely in modern time-domain surveys. Its eruptions in 2017 and 2026 give a recurrence time of 9.3 yr, one of the shortest known for a Galactic recurrent nova. We describe the discovery and observations of \obj\ in Section \ref{sec:obs} and analyze the 2026 eruption in Section \ref{sec:2026}. In Section \ref{sec:recur}, we compare the 2026 and 2017 eruptions and search archival observations for additional activity. We estimate the extinction and distance and analyze the quiescent system in Section \ref{sec:sys}. In Section \ref{sec:disc}, we compare \obj\ with the known Galactic recurrent novae and discuss constraints on its white dwarf. Finally, we summarize our conclusions and the prospects for finding more systems in Section \ref{sec:summary}. We make the photometry and reduced spectra presented in this paper available on Zenodo \citep{frostig2026zenodo}.

\section{Discovery and Observations}
\label{sec:obs}

On UT 2026-04-23 (MJD 61153.42), ZTF detected a new transient, ZTF26aatyimr, at RA $=18^{\rm h}43^{\rm m}58\fs56$, Dec $=+01\degr52\arcmin48\farcs46$ (J2000; $l = 33.76\degr$, $b = +2.52\degr$) with $r = 19.30 \pm 0.07$\,mag, 2.0\,days after the last non-detection at $r > 19.78$\,mag. The next day, the Daily CV Alert Project (DCAP) reported it to the Transient Name Server \citep{tns_dcap2026}, which assigned the name \obj. We identified it independently in a search for large-amplitude Galactic outbursts using ZTF data and obtained a near-infrared spectrum with SpeX on UT 2026-05-12 \citep{rayner2003} on the NASA Infrared Telescope Facility, which showed a classical nova. In archival data, \obj\ coincides with ASASSN-17cf, an outburst detected by ASAS-SN on UT 2017-02-09 \citep{shappee2014,kochanek2017}. We then searched the WISE Transient Pipeline (WTP), which performs image differencing on WISE and NEOWISE images from 2010 to 2024 \citep{WTP, mainzer2011,mainzer2014}, and found a bright infrared eruption in 2017 (WTP17aacyye) at the same position, as well as a smaller $W2$ brightening in 2010 (Section \ref{sec:archival}). Based on this spectrum and previous outburst activity, we announced \obj\ as a candidate recurrent nova \citep{atel17801}. Shortly after, \citet{atel17805} obtained optical spectra showing a heavily reddened Fe\,\textsc{ii} classical nova.

\subsection{Photometry}
\label{sec:phot}

\begin{figure*}[t]
\centering
\includegraphics[width=\textwidth]{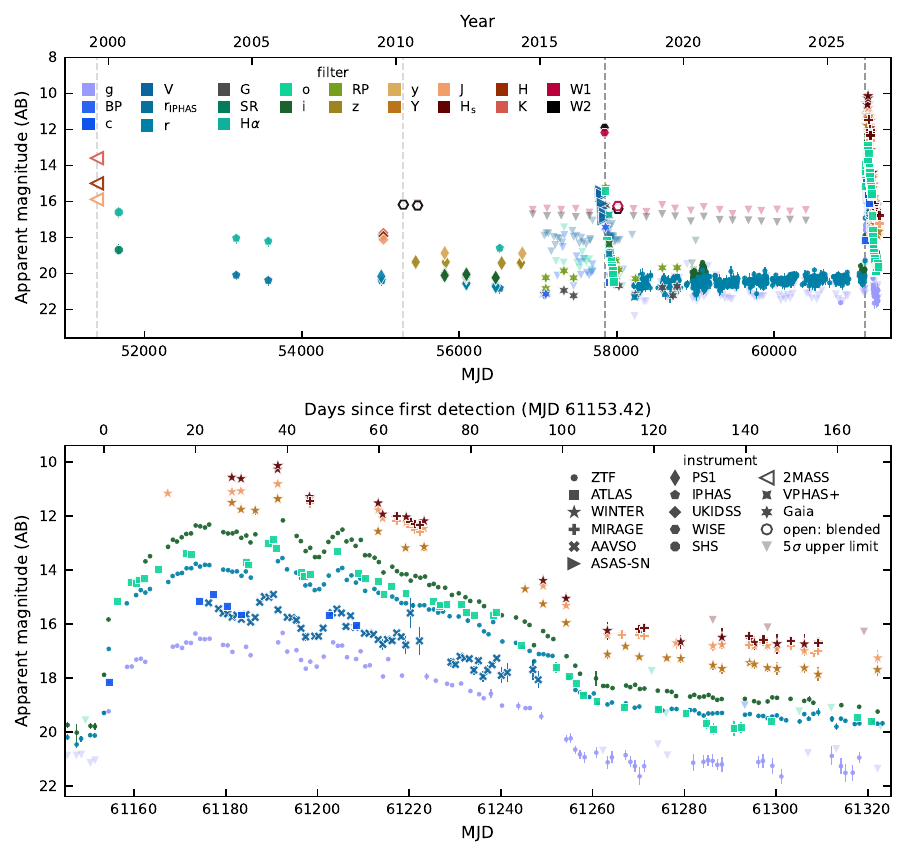}
\caption{\label{fig:lc} Multi-band light curve of \obj\ from 1999--2026 (top) and a zoom-in of the 2026 eruption (bottom), labeled by filter and instrument (Table~\ref{tab:phot}). Downward triangles show $5\sigma$ upper limits. Dashed lines mark the confirmed 2017 and 2026 eruptions (dark) and candidate 1999/2000 and 2010 epochs (light). Open symbols and WISE upper limits show photometry blended with a star 2.9\arcsec\ away. The bottom panel's upper axis shows days from MJD 61153.42, the first detection of the 2026 outburst in ZTF. The photometry in this figure is available on Zenodo \citep{frostig2026zenodo}.}
\end{figure*}

We combine photometry of the 2026 eruption with archival data from 1888 to 2026 (Table~\ref{tab:phot}; Figure~\ref{fig:lc}). For the 2026 eruption, we use ZTF, ATLAS, the American Association of Variable Star Observers (AAVSO) database\footnote{\url{https://www.aavso.org/data-download}}, and our own near-infrared observations. The archival data come from ASAS-SN, WISE and NEOWISE, Gaia Data Release 4 (DR4; \citealt{gaia2016,gaiadr4}), the VST Photometric H$\alpha$ Survey of the Southern Galactic Plane and Bulge (VPHAS+; \citealt{drew2014}), the Pan-STARRS1 survey (PS1; \citealt{chambers2016,flewelling2020}), the UKIRT Infrared Deep Sky Survey (UKIDSS; \citealt{lawrence2007,lucas2008}), the INT Photometric H$\alpha$ Survey of the Northern Galactic Plane (IPHAS; \citealt{Drew2005,Barentsen2014}) and its successor, the INT Galactic Plane Survey (IGAPS; \citealt{Monguio2020}), the SuperCOSMOS H$\alpha$ Survey (SHS; \citealt{Parker2005}), the Two Micron All Sky Survey (2MASS; \citealt{skrutskie2006}), and photographic plates from SuperCOSMOS \citep{Hambly2001} and the Digital Access to a Sky Century at Harvard (DASCH; \citealt{grindlay2012}) project. We report magnitudes in the AB system, except for the Johnson--Cousins $V$ and the near-infrared color--magnitude diagram (Section~\ref{sec:cmd}), which use Vega magnitudes. Figure~\ref{fig:lc} shows all photometry converted to AB.

\begin{deluxetable*}{lllrrll}
\tabletypesize{\small}
\tablecaption{Summary of the photometric data\label{tab:phot}}
\tablehead{\colhead{Survey} & \colhead{Dates (UT)} & \colhead{Bands} & \colhead{$N_{\rm det}$} & \colhead{$N_{\rm lim}$} & \colhead{Neighbor} & \colhead{References}}
\startdata
ZTF                   & 2018-03-29 to 2026-10-10 & $g$, $r$, $i$                      & 1023 & 131 & subtracted & \begin{tabular}[t]{@{}l@{}}\citealt{bellm2019}\\\citealt{masci2019}\end{tabular} \\
ATLAS                 & 2015-07-26 to 2026-10-09 & $c$, $o$                           & 85  & 42  & subtracted & \begin{tabular}[t]{@{}l@{}}\citealt{tonry2018}\\\citealt{smith2020}\end{tabular} \\
ASAS-SN               & 2015-02-27 to 2018-03-17 & $V$                                & 12  & 45  & blended    & \begin{tabular}[t]{@{}l@{}}\citealt{shappee2014}\\\citealt{kochanek2017}\end{tabular} \\
AAVSO                 & 2026-05-16 to 2026-07-27 & $V$                                & 56  & 0   & blended    & AAVSO\tablenotemark{a} \\
WINTER                & 2026-05-07 to 2026-10-09 & $Y$, $J$, $H_{\rm s}$              & 67  & 3   & fitted\tablenotemark{b} & \begin{tabular}[t]{@{}l@{}}This work\\\citealt{frostig2026}\\\citealt{mirar}\end{tabular} \\
MIRAGE                & 2026-06-07 to 2026-10-20 & $J$, $H_{\rm s}$                   & 26  & 0   & blended    & This work \\
Gaia & 2015-02-23 to 2019-10-10 & $G$, $G_{\rm BP}$, $G_{\rm RP}$    & 35  & 5   & resolved   & \begin{tabular}[t]{@{}l@{}}\citealt{gaia2016}\\\citealt{gaiadr4}\end{tabular} \\
WISE/NEOWISE\tablenotemark{c} & 2010-04-03 to 2024-04-02 & $W1$, $W2$                 & 6   & 38  & blended    & \begin{tabular}[t]{@{}l@{}}\citealt{wright2010}\\\citealt{mainzer2011}\\\citealt{mainzer2014}\\\citealt{de2023}\\\citealt{lang2014}\\\citealt{meisner2018}\end{tabular} \\
VPHAS+                & 2017-05-30, 2018-04-18   & $g$, $r$, $i$, H$\alpha$           & 4   & 1   & resolved   & \begin{tabular}[t]{@{}l@{}}\citealt{drew2014}\\\citealt{capaccioli2011}\\\citealt{kuijken2011}\end{tabular} \\
PS1                   & 2009-06-27 to 2014-05-23 & $g$, $r$, $i$, $z$, $y$            & 26  & 0   & resolved & \begin{tabular}[t]{@{}l@{}}\citealt{chambers2016}\\\citealt{flewelling2020}\end{tabular} \\
UKIDSS                & 2009-07-24               & $J$, $H$, $K$                      & 3   & 0   & resolved   & \begin{tabular}[t]{@{}l@{}}\citealt{lawrence2007}\\\citealt{lucas2008}\end{tabular} \\
IPHAS/IGAPS           & \begin{tabular}[t]{@{}l@{}}2004-06-11, 2005-07-23,\\2009-07-02, 2013-08-10\end{tabular} & H$\alpha$, $r$ & 8 & 0 & fitted & \begin{tabular}[t]{@{}l@{}}\citealt{Drew2005}\\\citealt{Barentsen2014}\\\citealt{Monguio2020}\end{tabular} \\
SuperCOSMOS H$\alpha$ & 2000-05-11               & H$\alpha$, SR                      & 2   & 0   & fitted     & \citealt{Parker2005} \\
2MASS                 & 1999-08-08               & $J$, $H$, $K_s$                    & 3   & 0   & blended    & \citealt{skrutskie2006} \\
SuperCOSMOS           & \begin{tabular}[t]{@{}l@{}}1950-07-18, 1980-08-10,\\1981-08-19, 1986-08-01\end{tabular} & $B_J$, $R$, $I$ & 6 & 0 & \nodata & \citealt{Hambly2001} \\
DASCH                 & 1888-06-19 to 1989-07-19 & $g$                                & 0   & 92  & \nodata    & \citealt{grindlay2012} \\
\enddata
\tablecomments{$N_{\rm det}$ are points with S/N $\geq 3$ and $N_{\rm lim}$ are $5\sigma$ upper limits. The individual measurements are available on Zenodo \citep{frostig2026zenodo}.}
\tablenotetext{a}{AAVSO International Database (\url{https://www.aavso.org/data-download})}
\tablenotetext{b}{From 2026-07-24 (MJD 61245); blended before.}
\tablenotetext{c}{WTP difference photometry for the 2017 eruption; our forced PSF photometry on the time-resolved unWISE coadds for 2010 and, as upper limits, for the other epochs.}
\end{deluxetable*}

A star $2\farcs88$ away is blended with the target in some surveys (Table~\ref{tab:phot}). PS1, VPHAS+, UKIDSS, and IPHAS resolve the two stars, and UKIDSS provides the only resolved near-infrared photometry. Difference imaging removes the neighbor from the ZTF \citep{masci2019}, ATLAS \citep{smith2020}, and WTP photometry, and we use the blended surveys only to measure brightening above quiescence. We convert the ZTF difference fluxes to total fluxes by adding the deblended PS1 quiescent flux.\footnote{For $g$, we use the PS1 stack magnitude, $g = 22.22 \pm 0.10$.} The quiescent source is below the ATLAS single-exposure limit, so we use the ATLAS difference fluxes directly. 

We observed the 2026 eruption in the near infrared with the Wide-field Infrared Transient Explorer (WINTER; \citealt{frostig2026}) at Palomar Observatory and the MDM Infrared Astronomy InGaAs Experiment (MIRAGE) on the 1.3\,m telescope at MDM Observatory. WINTER data were reduced by the WINTER data reduction pipeline implemented in \texttt{mirar} \citep{mirar}.\footnote{\url{https://github.com/winter-telescope/mirar}} %
MIRAGE data were acquired between UT 2026-05-07 and 2026-10-20. Each observation consisted of a sequence of dithered exposures in $J$ and $H_s$ bands. Dark correction, flat-fielding, astrometric and photometric calibration against the 2MASS catalog \citep{skrutskie2006} were carried out using standard techniques \citep{gattini}. We report aperture photometry magnitudes matched to the seeing at the epoch of observation.

In quiescence, VPHAS+ observed $g > 22.37$ ($5\sigma$), scaled from the neighbor detected in the same images. The DASCH plates give only upper limits, and the four SuperCOSMOS plates show the source at quiescence.

\subsection{Spectroscopy}
\label{sec:specobs}

\begin{figure*}[t]
\centering
\includegraphics[width=\textwidth]{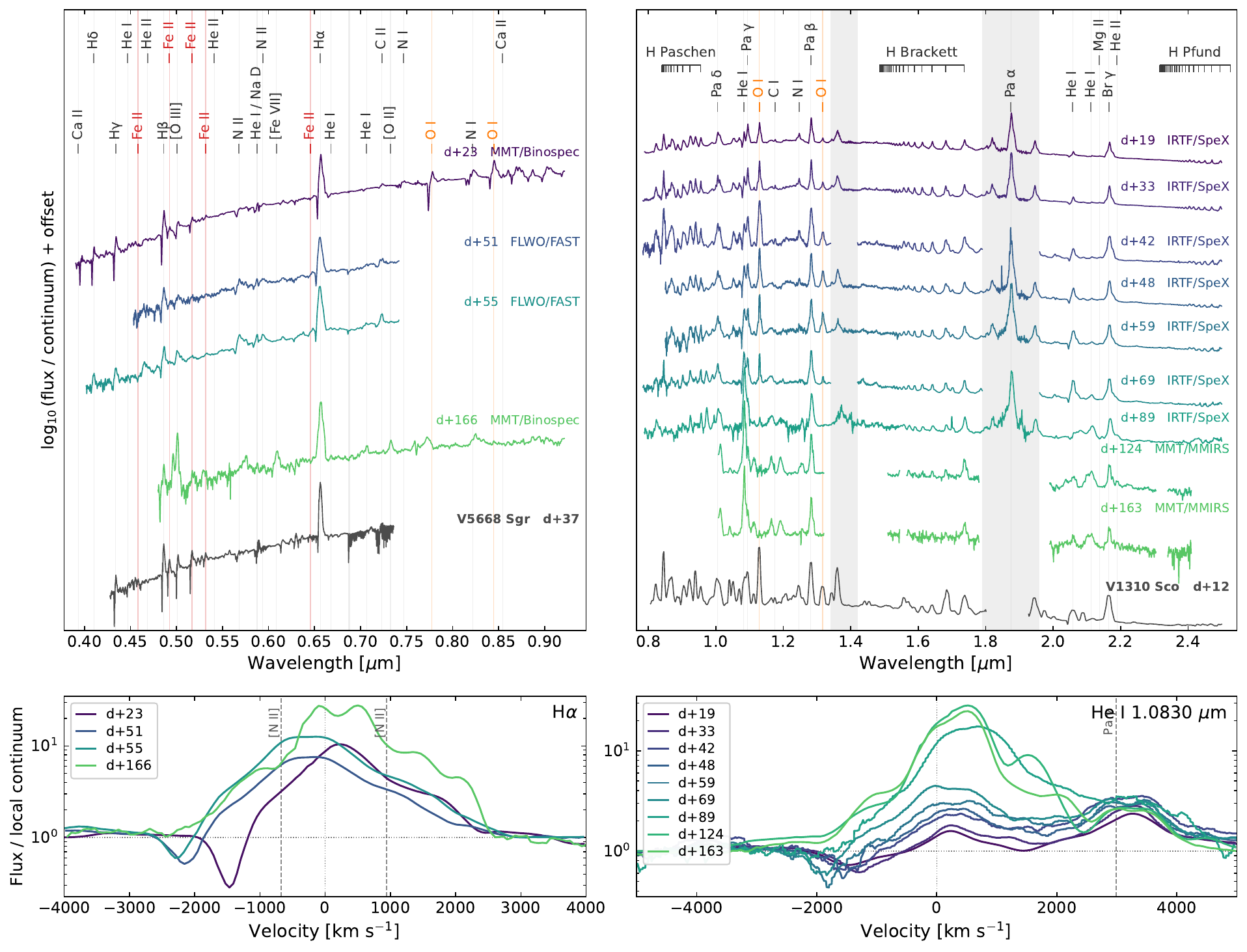}
\caption{\label{fig:spec} Spectroscopic evolution of the 2026 eruption of \obj. Top left: four optical spectra from Binospec on the MMT and FAST on the FLWO 1.5 m telescope. Top right: nine near-infrared spectra from SpeX on the IRTF and MMIRS on the MMT. Each spectrum is labeled by days since the first ZTF detection (MJD 61153.42) and offset for clarity (Table \ref{tab:spec}). The Fe \textsc{ii} novae V5668 Sgr (optical; \citealt{teyssier2019}) and V1310 Sco (near-infrared; \citealt{rudy2025}) are shown in black for comparison, reddened to $E(B-V) = 2.20$. Gray bands mark telluric absorption, and line identifications are marked above the spectra. Bottom: line profiles of H$\alpha$ (left) and He \textsc{i} 1.0830 \micron\ (right), showing the P Cygni absorption moving to larger velocities and then disappearing as the emission strengthens. The spectra are available on Zenodo \citep{frostig2026zenodo}.}
\end{figure*}

\begin{deluxetable}{lrlrl}
\tablecaption{Spectroscopic observations\label{tab:spec}}
\tablehead{\colhead{UT date} & \colhead{Phase (d)} & \colhead{Instrument} & \colhead{$R$} &
\colhead{Program (PI)}}
\startdata
2026-05-12    & $+19$  & IRTF/SpeX    & 1200      & 2026A082 (Frostig) \\
2026-05-16    & $+23$  & MMT/Binospec & 1340      & SAO-12-26A (Dong) \\
2026-05-26    & $+33$  & IRTF/SpeX    & 750       & 2026A082 (Frostig) \\
2026-06-04    & $+42$  & IRTF/SpeX    & 750       & 2026A062 (Karambelkar) \\
2026-06-10    & $+48$  & IRTF/SpeX    & 750       & 2026A082 (Frostig) \\
2026-06-13    & $+51$  & FLWO/FAST    & 1200      & 245 (Chen) \\
2026-06-17    & $+55$  & FLWO/FAST    & 1200      & 245 (Chen)  \\
2026-06-21    & $+59$  & IRTF/SpeX    & 750       & 2026A082 (Frostig) \\
2026-07-01    & $+69$  & IRTF/SpeX    & 750       & 2026A062 (Karambelkar)  \\
2026-07-21    & $+89$  & IRTF/SpeX    & 375       & 2026A082 (Frostig) \\
2026-08-25    & $+124$ & MMT/MMIRS    & 1000--1800 & SAO-3-26B (Frostig) \\
2026-10-02/04 & $+163$ & MMT/MMIRS    & 1000--1800 & SAO-3-26B (Frostig) \\
2026-10-06    & $+166$ & MMT/Binospec & 1340      & SAO-19-26B (Dong) \\
\enddata
\tablecomments{Phase is days since the first ZTF detection (MJD 61153.42). SpeX used the
short-wavelength cross-dispersed mode (0.7--2.5\,\micron), MMIRS the zJ, H3000, and K3000 grisms
(0.95--2.4\,\micron), Binospec the 270 line\,mm$^{-1}$ grating (0.39--0.92\,\micron), and FAST
covers 0.35--0.74\,\micron. The resolving power, $R$, is estimated from the slit width (0\farcs5, 0\farcs8, or 1\farcs6) for SpeX, adopted from the nominal value for the 1\arcsec\ slit for Binospec, and measured from sky emission lines for FAST and MMIRS. The reduced spectra are available on Zenodo \citep{frostig2026zenodo}.}
\end{deluxetable}

We obtained nine near-infrared and four optical spectra of the 2026 eruption (Table \ref{tab:spec}, Figure \ref{fig:spec}). We observed seven of the near-infrared spectra with SpeX on the NASA Infrared Telescope Facility and reduced them with \texttt{pyspextool} \citep{cushing2004}, correcting for telluric absorption with an A0V standard. We obtained the two later near-infrared spectra with MMIRS \citep{mcleod2012} on the MMT and reduced them with the MMIRS pipeline \citep{chilingarian2015}. Because the three MMIRS grisms were taken as separate exposures, we scale each to the flux calibration of the day $+89$ SpeX spectrum.

At optical wavelengths, we observed \obj\ with Binospec \citep{fabricant2019} on the MMT and with FAST \citep{fabricant1998} on the 1.5 m Tillinghast telescope at the Fred Lawrence Whipple Observatory. The Binospec spectra were reduced, flux-calibrated, and telluric-corrected with PypeIt \citep{pypeit2020}, and the FAST spectra were reduced with IRAF \citep{tody1986,iraf}.

SPHEREx \citep{bock2026} observed \obj\ during the rise of the 2026 eruption, from UT 2026-05-04 to 2026-05-14 (days $+11$ to $+21$). A low-resolution 0.75--5\,\micron\ spectrum combined from these visits shows strong emission lines (presented in Cuevas et al., in prep.). Gaia DR4 also includes a low-resolution BP/RP spectrum from the 2017 decline (Section \ref{sec:2017}, Figure \ref{fig:gaia}).

\section{The 2026 Eruption}
\label{sec:2026}

\subsection{Light curve, amplitude, and decline times}
\label{sec:lc}

\obj\ rose rapidly in the day after its first detection before slowing down, reaching a first maximum 20 days later (Figure \ref{fig:lc}, bottom). Two more peaks followed, separated by dips of up to $\sim$1 mag, with the second, brightest peak at ZTF $r = 13.57$ on UT 2026-06-01. This multi-peaked evolution places \obj\ in the J (``jitter'') class of \citet{strope2010}, like the 2011 eruption of T~Pyx \citep{surina2014}. Relative to quiescence (Table \ref{tab:quiescent}), the eruption brightened by 7--8 mag in $r$, $i$, and $J$.

Measured from the global maximum (UT 2026-05-30), the times for the AAVSO $V$-band light curve to decline by 2 and 3 mag are $t_2 = 34.1 \pm 1.5$ d and $t_3 = 53 \pm 6$ d, placing \obj\ among moderately fast classical novae \citep{payne1964}, but slow for a recurrent nova (See section \ref{sec:comp}). ZTF $r$ gives similar decline times. About 60 d after maximum ($\sim$100 days after first detection), the decline briefly steepened, then slowed to $\sim$0.02 mag d$^{-1}$ in both the optical and near-infrared until the end of coverage. During the decline in the light curve, the optical colors ($g$ - $r$) become bluer and the near-infrared colors ($J$ - $H_s$) stay constant, showing no reddening from dust formation.

\subsection{Spectroscopic evolution}
\label{sec:spec}

The spectra classify the 2026 outburst as a nova eruption (Figure \ref{fig:spec}). Strong hydrogen recombination lines dominate the spectra, across the Balmer, Paschen, Brackett, and Pfund series, along with He \textsc{i}, O \textsc{i}, and weaker N \textsc{ii} and C \textsc{ii}. Many of the hydrogen and He \textsc{i} lines show P Cygni profiles, with blueshifted absorption from the expanding ejecta. These strong emission lines and P Cygni profiles support a nova classification rather than a dwarf nova outburst, since dwarf novae in outburst typically show broad Balmer absorption from the optically thick disk \citep{morales2002}.

Several spectral features show the Fe~\textsc{ii} phase in AT~2026lck. \citet{aydi2024} argue that all novae likely pass through this phase while their ejecta are optically thick. The earliest optical spectrum shows Fe \textsc{ii} with P Cygni profiles, and the near-infrared spectra show C \textsc{i} emission through day $+42$, which is characteristic of Fe \textsc{ii} novae \citep{banerjee2012}. The lines are also narrower than in He/N novae \citep{williams1992}, and only show He \textsc{ii} and coronal lines after two months. The spectra closely resemble the Fe \textsc{ii} novae V5668 Sgr \citep{teyssier2019} and V1310 Sco \citep{rudy2025} at similar phases (Figure \ref{fig:spec}).

The emission lines show several velocity components. Many of the lines have a narrow core with FWHM $\approx 700$--1600 km s$^{-1}$ across lines and epochs (1100--1600 km s$^{-1}$ in H$\alpha$) and a broad base that extends to $\approx\pm2200$ km s$^{-1}$. The P Cygni absorption moves to larger blueshifts with time, from $\sim-1500$ km s$^{-1}$ in the first month to $\sim-2100$ km s$^{-1}$ by day $+69$ in He \textsc{i} 1.0830 \micron, with similar evolution in H$\alpha$. Both features are common in classical novae and point to more than one outflow, with a slower and a faster component \citep{aydi2020}. By day $+89$ the He \textsc{i} emission shows strong emission with no absorption. By days $+124$--166 the spectra are nebular, with He \textsc{ii} 1.0124 \micron\ in the near-infrared and strong [O \textsc{iii}] and [Fe \textsc{vii}] in the optical.

\section{Evidence for Recurrence}
\label{sec:recur} \label{sec:2017} \label{sec:archival}
The strongest evidence for recurrence comes from the large-scale outburst in 2017. While surveys missed the rise and peak of the outburst, the fading of the 2017 event in ATLAS, NEOWISE, Gaia, and ASAS-SN closely matches the fading of the 2026 nova eruption. The brightest 2017 detection was $V = 15.5$, implying an outburst of at least 5.5 magnitudes. Lining up the 2017 and 2026 declines shows that the light curves match in $V$ and $o$ to within 0.5 mag for the majority of the decline (See Section \ref{sec:comp} and Figure~\ref{fig:comp} for further discussion). VPHAS+ imaging at the end of the 2017 outburst resolves the target from its neighbor, confirming the same position as \obj.

\begin{figure}[t]
\centering
\includegraphics[width=\columnwidth]{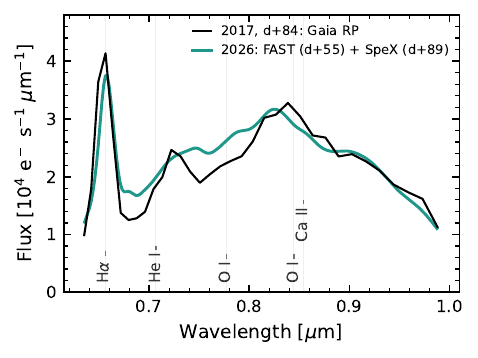}
\caption{\label{fig:gaia} Gaia RP spectrum of the 2017 eruption of \obj\ (UT 2017-04-15) compared with a synthetic Gaia RP spectrum of the 2026 eruption around the same phase. The synthetic spectrum combines FAST and SpeX spectra, each scaled to the 2026 ZTF light curve on day +84 using the Gaia DR4 instrument model.}
\end{figure}

Gaia obtained a low-resolution BP/RP spectrum during the 2017 decline (UT 2017-04-15) that exhibits strong H$\alpha$ emission \citep{gaiadr4}. To compare the spectra of the two eruptions at equivalent phases, we generate a synthetic BP/RP spectrum from the 2026 FAST (day +55) and SpeX (day +89) spectra, scaled to the 2026 light curve on day +84, using the Gaia DR4 instrument model \citep{GaiaXPy}. The synthetic spectrum closely reproduces the observed 2017 RP spectrum without any scaling to the 2017 data (Figure \ref{fig:gaia}).

Lining up the 2017 and 2026 light curves implies a recurrence interval of 9.3 yr. The field was well covered by ZTF, ATLAS, and other surveys between the two outbursts, so it is unlikely another nova-like eruption occurred on a shorter timescale.

Sparser archival data before 2015 show evidence for earlier eruptions or other variability in the system. In 1999, 2MASS observed the source 2--4 mag brighter in $H$ and $K_s$ than later UKIDSS data, after subtracting the neighbor's UKIDSS flux. In 2000, a SuperCOSMOS H$\alpha$ Survey plate shows the source 1.7 mag brighter than in 2004–2013. These observations provide evidence for a potential ongoing eruption around 1999--2000. WISE also observed the target $\sim$0.6--0.7 mag brighter in the $W2$ band during two visits in 2010, compared to the baseline brightness in 2014--2024. The 2010 activity could be part of an eruption or other variability in the system.

Photographic plates provide coverage of the field from 1888 but do not detect any outbursts or variability. DASCH data from 1888 to 1989 rule out a \obj-like eruption in only 4\% of the time covered. Other archival observations from SuperCOSMOS (1950--1986), IPHAS, UKIDSS, and PS1 show no eruptions, but the coverage is sparse.

\begin{figure*}[t]
\centering
\includegraphics[width=0.75\textwidth]{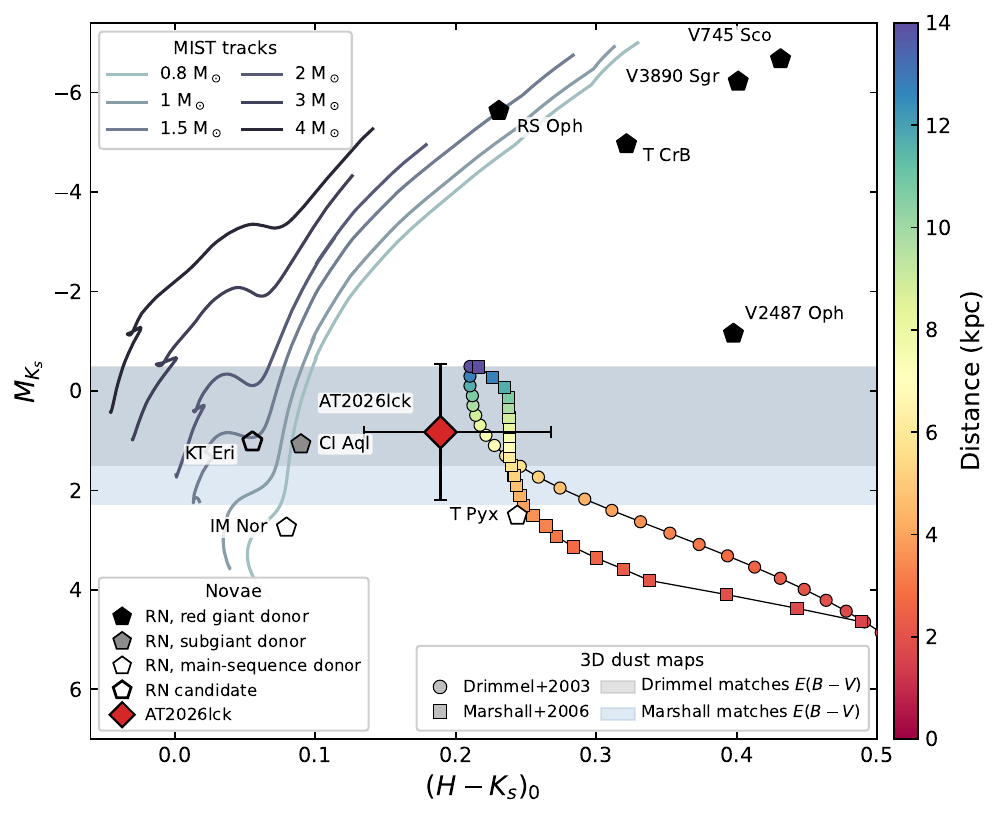}
\caption{Quiescent near-infrared color--magnitude diagram of \obj, $(H-K_s)_0$ versus $M_{K_s}$. The red diamond marks \obj\ dereddened with $E(B-V)=2.20$ and placed at 7.5 kpc, the logarithmic midpoint of the estimated 4--14 kpc distance range. The horizontal error bar combines the $H$ and $K$ photometric errors in quadrature with the change in color over $E(B-V)=1.89$--2.30, and the vertical bar spans 4--14 kpc. Gray-blue lines are MIST solar-metallicity evolutionary tracks for 0.8--4 M$_\odot$, from the zero-age main sequence to the tip of the red-giant branch \citep{choi2016,dotter2016}. Following \citet{de2023}, the colored symbols show where \obj\ would lie at each trial distance (color bar) if dereddened with the extinction that the 3D dust map of \citet{drimmel2003} (circles) or \citet{marshall2006} (squares) gives at that distance. The gray and blue horizontal bands mark the range of $M_{K_s}$ over which the \citet{drimmel2003} and \citet{marshall2006} maps, respectively, give an $E(B-V)$ within our adopted range of 1.89--2.30. Pentagons show other recurrent novae, shaded by donor type from \citet{darnley2012}, including candidate recurrent nova KT~Eri \citep{schaefer2022}. We use the 2MASS photometry and extinctions of \citet{darnley2012}, with Gaia DR3 distances \citep{bailerjones2021} where the parallax is significant. For V745~Sco and V3890~Sgr we use  \citet{jamnik2026}. \citet{darnley2012} give only upper limits for CI~Aql and IM~Nor, so we use their quiescent magnitudes from the UKIDSS and VVVX survey catalogs, respectively.}
\label{fig:cmd_hk}
\end{figure*}

\begin{figure*}[t]
\centering
\includegraphics[width=0.7\textwidth]{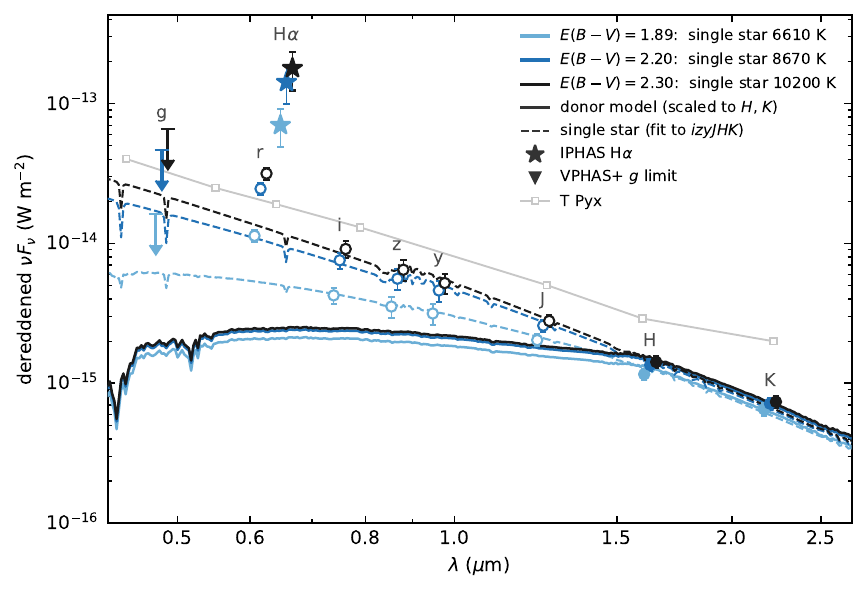}
\caption{\label{fig:sed} Quiescent SED of \obj, dereddened with $E(B-V) = 1.89$ (light blue), 2.20 (dark blue), and 2.30 (black). Solid lines show the donor model at 7.5\,kpc, a $\log g = 3$ PHOENIX (BT-Settl) photosphere at the temperature of a 1 $M_\odot$ MIST track at our $M_{K_s}$ (4900 K), scaled to the UKIDSS $H$ and $K$ fluxes (filled circles). Dashed lines show a single photosphere fitted to all six points from $i$ to $K$ (6600, 8700, and 10200 K), which leaves no excess. Open circles mark PS1 $r$, $i$, $z$, and $y$ and UKIDSS $J$. Stars mark the median IPHAS H$\alpha$ flux, which is dominated by line emission, and arrows mark the VPHAS+ $g$-band $5\sigma$ upper limit. Gray squares show the dereddened quiescent SED of T~Pyx before its 2011 eruption at $E(B-V) = 0.25$ and 2.6\,kpc with data from \citet{schaefer2010}. Points are offset slightly in wavelength for clarity.}
\end{figure*}

\section{The Quiescent System}
\label{sec:sys}

\subsection{Extinction and Distance}
\label{sec:ext}

\begin{deluxetable}{lcc}
\tablecaption{Reddening estimates\label{tab:ebv}}
\tablehead{\colhead{Method} & \colhead{$E(B-V)$} & \colhead{$A_V$}}
\startdata
$(B-V)_0$ at maximum & $2.08 \pm 0.32$ & $6.45 \pm 0.97$ \\
$(V-J)_0$ at maximum & $2.11 \pm 0.27$ & $6.54 \pm 0.84$ \\
$(g-J)_0$ at maximum & $2.20 \pm 0.06$ & $6.82 \pm 0.20$ \\
$(r-J)_0$ at maximum & $1.89 \pm 0.06$ & $5.86 \pm 0.20$ \\
K\,\textsc{i} 7699\,\AA\tablenotemark{a} & $2.20^{+0.49}_{-0.31}$ & $6.82^{+1.52}_{-0.97}$ \\
SFD total column & $2.30 \pm 0.37$ & $7.13 \pm 1.15$ \\
SF11 total column & $1.98 \pm 0.32$ & $6.14 \pm 0.98$ \\
\enddata
\tablenotetext{a}{$2\sigma$ range.}
\end{deluxetable}

We estimate the extinction and distance of \obj\ from the 2026 eruption, but note that both are uncertain. Two independent measurements give consistent estimates of the reddening (Table \ref{tab:ebv}): the colors of the nova near maximum compared to the intrinsic colors of novae \citep{de2021,craig2025,chong2025}, and the equivalent width of interstellar K\,\textsc{i} 7699\,\AA\ absorption \citep{munari1997}. The measured K\,\textsc{i} equivalent width goes beyond the range of the \citet{munari1997} sample, leading to a larger uncertainty. Because H$\alpha$ contributes flux to $r$, the $(r-J)$ color gives a lower limit, and the
\citet[][SFD]{schlegel1998} dust map gives an upper limit from the total Galactic column. The \citet{schlafly2011} recalibration of this map gives a lower total line-of-sight reddening at $E(B-V) = 1.98$.  We do not use diffuse interstellar bands to estimate the reddening due to the low spectral resolution of our data ($R \lesssim 2000$). We use the \citet{gordon2023} extinction law with $R_V = 3.1$.

We use three representative values throughout this work, $E(B-V) = 1.89$, 2.20, and 2.30, corresponding to the $(r-J)$ lower limit, the value from both $(g-J)$ and K\,\textsc{i}, and the SFD column. This makes \obj\ the most extinguished Galactic recurrent nova known, followed by V745~Sco with $E(B-V) = 1.0 \pm 0.2$ \citep{schaefer2010}.

Comparing the reddening of \obj\ to 3D dust maps gives a lower limit on the distance to \obj, but does not fully constrain the distance. The \citet{marshall2006} and \citet{drimmel2003} maps along this line of sight suggest a distance of 3.9 and 5.6 kpc at $E(B-V)=1.89$, and neither dust map reaches $E(B-V)=2.20$. The Bayestar19 \citep{green2019} and \citet{chen2019} maps end at 2.4 and 2.2 kpc, before reaching $E(B-V)=1.89$. \obj\ is therefore at least 4 kpc away. Because the reddening is close to the total Galactic column, nearly all the dust in this sightline is in front of \obj, and $E(B-V)$ stops increasing beyond $\sim$5 kpc, meaning the dust maps cannot set an upper limit on distance. The maximum magnitude--rate of decline (MMRD) relation of \citet{dellavalle1995} gives a distance of 11--19 kpc. However, recurrent novae are usually fainter at peak than the MMRD relation predicts \citep{schaefer2010} and are not typically reliable for recurrent novae. The Gaia DR4 parallax is too uncertain to constrain the distance \citep{gaiadr4}, but the proper motion matches Galactic rotation for a star at 7--12\,kpc and places \obj\ within 14\,kpc (95\% confidence). We therefore report distance-dependent quantities for 4--14 kpc, based on the dust map measurements and the Gaia DR4 proper motion. 

\subsection{Near-infrared color-magnitude diagram}
\label{sec:cmd}

Figure~\ref{fig:cmd_hk} shows \obj\ on a near-infrared color--magnitude diagram, using UKIDSS photometry from 2009 (Table~\ref{tab:quiescent}) and the reddening and distance ranges from Section~\ref{sec:ext}. Near-infrared color--magnitude diagrams can separate nova systems with main-sequence, subgiant, and red-giant donors, because the accretion disk contributes the least at these wavelengths \citep{darnley2012}.

Over the adopted reddening and distance ranges, \obj\ has $M_{K_s} = -0.6$ to $+2.3$, at least 4\,mag fainter than the four recurrent novae with confirmed red-giant donors \citep{darnley2012,jamnik2026}. This argues against a large red-giant donor like that of RS~Oph. Instead, \obj\ is closer to systems like T~Pyx, which has a low-mass donor and a bright accretion disk \citep{uthas2010,godon2024}.

The plotted MIST evolutionary tracks \citep{choi2016,dotter2016} serve as a rough guide to the potential donor's size. On the 1\,$M_\odot$ track, the measured $M_{K_s}$ could match a subgiant just past the main sequence at 4\,kpc or a lower red-giant-branch star at 14\,kpc. Lacking further data, we use this track to model the donor in Section~\ref{sec:sed}. However, \obj\ and T~Pyx both lie 0.1--0.2\,mag redder in $(H-K_s)_0$ than the MIST tracks, possibly due to light from an accretion disk \citep{berriman1985}.

\subsection{Quiescent spectral energy distribution}
\label{sec:sed}

\begin{deluxetable}{llcc}
\tablecaption{Quiescent photometry\label{tab:quiescent}}
\tablehead{\colhead{Band} & \colhead{Survey} & \colhead{Years} & \colhead{AB magnitude}}
\startdata
$g$       & VPHAS+      & 2018      & $>22.37$         \\
$r$       & PS1         & 2009--2013 & $20.61 \pm 0.10$ \\
$i$       & PS1         & 2011--2013 & $20.16 \pm 0.10$ \\
$z$       & PS1         & 2010--2014 & $19.41 \pm 0.10$ \\
$y$       & PS1         & 2011--2014 & $18.90 \pm 0.11$ \\
H$\alpha$ & IPHAS/IGAPS & 2004--2013 & $18.13 \pm 0.29$ \\
$J$       & UKIDSS      & 2009      & $18.16 \pm 0.03$ \\
$H$       & UKIDSS      & 2009      & $17.91 \pm 0.03$ \\
$K$       & UKIDSS      & 2009      & $17.80 \pm 0.04$ \\
\enddata
\end{deluxetable}

Figure \ref{fig:sed} shows the quiescent spectral energy distribution (SED) of \obj, using photometry that resolves \obj\ from its neighbor (Table \ref{tab:quiescent}). The dereddened SED mostly follows a power law, $F_\nu \propto \nu^{\alpha}$, with $\alpha = 0.9$--1.4 for $E(B-V) = 1.89$--2.30, similar to the SED of T~Pyx. We consider two interpretations of the SED using PHOENIX stellar atmosphere models (BT-Settl; $\log g = 3$; \citealt{allard2003,allard2012}). 

In the first model, the donor star accounts for the near-infrared emission with an accretion disk adding significant flux at shorter wavelengths. Following the color--magnitude analysis in Section~\ref{sec:cmd}, we model the donor as a 1\,$M_\odot$ star on the MIST track and match the temperature to the absolute magnitude in $K_s$. The photosphere models are scaled to the $H$ and $K$ photometry. Over the reddening and distance ranges, these models span 5500\,K and 1.5\,$R_\odot$ at 4\,kpc to 4600\,K and 6.5\,$R_\odot$ at 14\,kpc. Following \citet{jamnik2026}, we integrate the excess emission above the stellar model to estimate the accretion rate (Equation \ref{eq:lacc}, Section \ref{sec:wd}).

Alternatively, a single photospheric model provides a good fit to most of the photometry. In this model, the stellar temperature ranges from 6600--10200\,K at $E(B-V)=1.89$--2.30 and the radii span 1--5\,$R_\odot$ over 4--14\,kpc. For lower reddening values, the models match an F-type subgiant donor. At higher reddening, the inferred temperature is unusually high for a nova donor and the emission may instead be explained by a luminous accretion disk, similar to the interpretation of T~Pyx by \citet{godon2024}. The available photometry cannot distinguish between these models, but future quiescent observations could help identify the emission source.

\subsection{Is the archival photometry quiescent?}
\label{sec:quiescence}

Sections \ref{sec:cmd} and \ref{sec:sed} assume that the  archival photometry shows \obj\ in stable quiescence, which may not be true. While the data are mostly stable between outbursts and the candidate outbursts discussed, the system shows some variation between outbursts. For example, its $r$ brightness faded by 0.7 mag across the IPHAS observations. Additionally, large gaps in coverage mean other outbursts could have been missed. 

Further study with resolved optical and near-infrared photometry over the next few years will test whether \obj\ returns to its 2004--2013 brightness (Table \ref{tab:quiescent}) or continues to fade. Furthermore, a near-infrared spectrum about a year after the eruption can test the donor directly. A star near 4700 K, as in the donor model of Section \ref{sec:sed}, would show CO absorption at 2.29 $\mu$m, while a single warmer source would show none.

\subsection{Periodicity search}
\label{sec:period}

We search the quiescent ZTF $r$-band light curve for an orbital period. Box least squares and Lomb--Scargle periodograms show no significant periodicity, using the methods of \citet{householder2026} and \citet{burdge2020}. We also find no periodicity in the late decline of the 2026 eruption (100 to 170 days after first detection) when orbital modulation can appear in recurrent novae such as U Sco \citep{schaefer2011}.

\begin{figure*}[t]
\centering
\includegraphics[width=\textwidth]{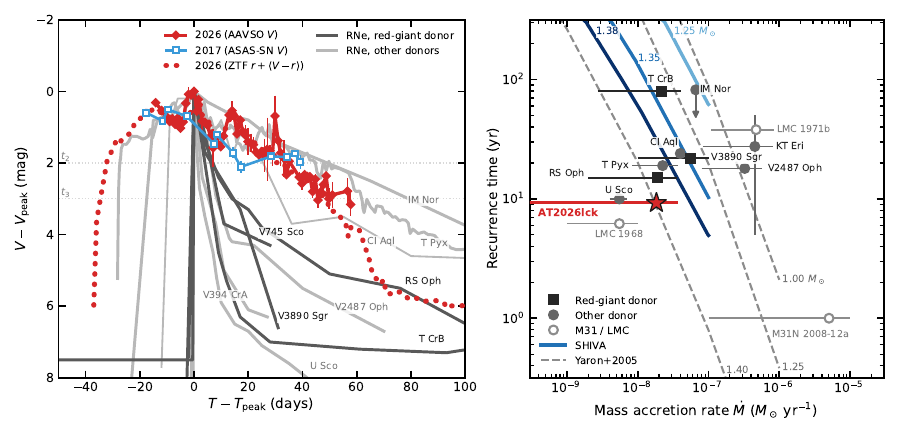}
\caption{\label{fig:comp}  \obj\ compared with the known recurrent novae. Left: $V$-band light curves relative to peak, adapted from \citet{schaefer2010}, with red-giant-donor systems in dark gray and other donors in light gray. For T Pyx, instead of the \citet{schaefer2010} template we show nightly AAVSO $V$ medians from the 2011 eruption to showcase the jitters in the light curve, similar to \obj. The 2017 eruption of \obj\ is shifted by 9.3 yr to align with 2026 (Section \ref{sec:2017}), with no shift in magnitude. The dotted red line shows ZTF $r$, offset by the median $V-r = 1.63$ over the 48 nights with both AAVSO $V$ and ZTF $r$. Right: Recurrence time against mass accretion rate, adapted from \citet{kormpakis2025}, for the recurrent novae in their compilation. Squares mark red-giant donors and open circles mark novae in M31 and the LMC. The \obj\ mass accretion rate comes from the flux excess above the donor model in Section~\ref{sec:wd}. Solid blue lines show the SHIVA models of \citet{kormpakis2025} for $M_{\rm WD} = 1.38$, 1.35, and 1.25 $M_\odot$, digitized from their Figure 3. Dashed lines show the \citet{yaron2005} models for 1.00, 1.25, and 1.40 $M_\odot$ at $T_{\rm WD} = 30$ MK.}
\end{figure*}

\section{Discussion}
\label{sec:disc}

\subsection{Comparison with the known Galactic recurrent novae}
\label{sec:comp}

Figure \ref{fig:comp} compares the $V$-band light curves of \obj\ with those of the known Galactic recurrent novae. \obj\ declines relatively slowly, but within the range of recurrent novae. The four recurrent novae with red giant donors decline much faster than \obj. Instead, \obj\ declines on comparable timescales to CI~Aql, T~Pyx, and IM~Nor, which have orbital periods $<1$\,d and main-sequence or subgiant donors \citep{schaefer2010,patterson2017,patterson2022}. %

All ten previously known Galactic recurrent novae show He~\textsc{ii} emission near maximum, and half also show [Fe~\textsc{x}] or higher-ionization iron lines \citep{pagnotta2014}. In contrast, \obj\ shows neither feature near maximum, with He~\textsc{ii} and [Fe~\textsc{vii}] emerging only during the nebular phase. Aside from these spectroscopic differences, \obj\ satisfies most of the criteria for identifying recurrent novae outlined by \citet{pagnotta2014}.

Of the known Galactic recurrent novae, \obj\ shares several similarities with T~Pyx in quiescence and eruption. Both systems decline slowly and show jitters during eruption (Figure~\ref{fig:comp}; \citealt{surina2014}) and have similar near-infrared colors, luminosities, and SEDs (Sections~\ref{sec:cmd} and \ref{sec:sed}). T~Pyx has a 1.8\,hr orbital period and a very low-mass donor \citep{uthas2010,patterson2017}, and its accretion disk likely dominates its near-infrared light \citep[][but see \citealt{schaefer2026}]{godon2024}. With only 9.3\,yr between its two eruptions, \obj\ recurred more quickly than T~Pyx (12--45\,yr). Only U~Sco and RS~Oph have erupted on similarly short timescales: U~Sco erupts every 8--12\,yr, and RS~Oph has erupted two times 9\,yr apart \citep{schaefer2010,schaefer2022}.

\subsection{White-dwarf mass and accretion rate}
\label{sec:wd}

A recurrence time of 9.3 yr implies a white dwarf with mass above 1 $M_\odot$ with a high accretion rate \citep{wolf2013}. Without a well-characterized progenitor (Section \ref{sec:sys}), we use nova models to relate the white-dwarf mass and accretion rate. Figure \ref{fig:comp} shows the recurrence time versus mass accretion rate for different white-dwarf masses in two sets of models. A 9.3 yr recurrence time requires $\dot{M} = 2\times10^{-8}$ to $2.5\times10^{-7} M_\odot\,{\rm yr}^{-1}$ for $M_{\rm WD} = 1.40$ to $1.12\,M_\odot$ in the \citet{yaron2005} models, and $\dot{M} \approx 6\times10^{-8} M_\odot\,{\rm yr}^{-1}$ for $M_{\rm WD} = 1.38\,M_\odot$ in the \citet{kormpakis2025} models. \citet{wolf2013} modeled the shortest recurrence time possible at each white-dwarf mass, just below the accretion rate where hydrogen burns steadily and no nova occurs. In their models, the shortest recurrence time is 13.4 yr at $1.1\,M_\odot$ and 4.3 yr at $1.2\,M_\odot$, so a 9.3 yr recurrence time requires $M_{\rm WD} \gtrsim 1.1\,M_\odot$. We use the \citet{yaron2005} models only above $1.12\,M_\odot$, since a lower-mass white dwarf would burn hydrogen steadily at the required accretion rate.

Alternatively, we estimate the accretion rate from the SED. Using the first model of Section~\ref{sec:sed}, we integrate the excess flux above the donor star model as a proxy for accretion. Following \citet{jamnik2026}, we relate the luminosity of the accretion disk to the accretion rate as
\begin{equation}
L_{\rm acc} = \frac{G M_{\rm WD}\,\dot{M}}{2R_{\rm WD}}.
\label{eq:lacc}
\end{equation}
We integrate from $g$ to $H$, including H$\alpha$. Over the distance and reddening ranges, the excess is 2--100\,$L_\odot$. For white-dwarf masses of 1.12--1.38\,$M_\odot$, with radii from \citet{nauenberg1972}, this corresponds to $\dot{M} = 2\times10^{-10}$ to $4\times10^{-8}\,M_\odot\,{\rm yr}^{-1}$. Assuming the accretion luminosity is brightest in the ultraviolet, where we do not have SED coverage, these estimates are lower limits. The upper end of this range overlaps with predictions for a  1.40 $M_\odot$ white dwarf in the \citet{yaron2005} models and the measured accretion rates of T~Pyx, U~Sco, RS~Oph, and LMC~1968 (Figure \ref{fig:comp}).

The quiescent H$\alpha$ emission gives another estimate of $\dot{M}$ that does not depend on the donor model. The H$\alpha$ emission alone represents 0.5--14 $L_\odot$, which implies $\dot{M} > 6\times10^{-11}$ to $5\times10^{-9} M_\odot {\rm yr}^{-1}$ from Equation (\ref{eq:lacc}). However, its equivalent width is unusually large for old novae in quiescence \citep{tappert2014}, and in disk-accreting cataclysmic variables  strong H$\alpha$ emission usually indicates a low accretion rate \citep{patterson1984,witham2006}.

The SED and H$\alpha$ models give lower limits on the accretion rate that are consistent with the rates predicted by nova models for a 9.3\,yr recurrence time. An accretion disk around a massive white dwarf should radiate primarily in the ultraviolet, where the high extinction toward \obj\ obscures most of the emission. The available photometric limits therefore provide only weak constraints on the accretion rate.

\section{Summary and Conclusions}
\label{sec:summary}

We present \obj, a new Galactic recurrent nova identified from eruptions observed in 2017 and 2026 by modern time-domain surveys. We found the 2026 eruption in a search for large-amplitude Galactic outbursts in ZTF data and confirmed its nova classification with optical and near-infrared spectroscopy. It brightened by $\sim$7\,mag to $r = 13.6$ and declined slowly, with $t_3 = 53$\,d. Archival survey observations recorded the decline of a 2017 eruption. Both its light curve and a Gaia spectrum from the decline match the 2026 eruption. Lining up the two light curves gives a recurrence time of 9.3\,yr. Archival data also provide preliminary evidence for earlier eruptions or other activity in 1999--2000 and 2010.

Among Galactic recurrent novae, T~Pyx provides the closest comparison to \obj, with similar quiescent near-infrared properties and a similarly slow eruption with jitters. However, \obj\ recurred more quickly than T~Pyx, and only U~Sco and RS~Oph have shown similarly short recurrence times. Unlike previously known recurrent novae, \obj\ shows no He\,\textsc{ii} or [Fe\,\textsc{x}] emission near maximum and instead exhibits spectra typical of Fe\,\textsc{ii} classical novae. In quiescence, \obj\ is at least 4\,mag fainter in $K_s$ than the recurrent novae with confirmed red-giant donors. Models fitting the quiescent SED could match a luminous accretion disk, like in T~Pyx, or a combination of a donor near the base of the red-giant branch with an accretion disk. Both interpretations depend on the uncertain distance and whether the archival observations represent stable quiescence. Continued resolved photometry and near-infrared spectroscopy will test the proposed donor and the system's return to quiescence. Nova models imply that this recurrence time requires a white dwarf with $M_{\rm WD} \gtrsim 1.1\,M_\odot$, although the mass and accretion rate are degenerate.

Long-term monitoring with time-domain surveys now provides a direct way to identify more Galactic recurrent novae. Newly discovered novae can be checked for earlier eruptions at the same position, as shown in this work with \obj. These surveys already cover the recurrence times of systems like \obj\ and U Sco, and continued monitoring will extend the search to longer recurrence times. Optical surveys such as ASAS-SN, ATLAS, and ZTF observe the plane often but miss eruptions reddened  by extinction. NEOWISE could detect extincted systems but had a six-month cadence. Cuevas et al. (in prep.) search 15 yr of NEOWISE and 8 yr of ZTF data for recurring Galactic outbursts and find only one recurrent nova, \obj. Their simulations show that the search detects only $\sim$15\% of systems like \obj, so such systems may produce a few percent of Galactic nova eruptions, consistent with the rapid recurrent novae in M31 \citep{shafter2026}. These results suggest a hidden population of Galactic recurrent novae with short recurrence times. 

Over the coming decade, deeper optical monitoring with Rubin and more frequent infrared observations with WINTER, Gattini, PRIME, and Cryoscope will improve sensitivity to eruptions missed by earlier surveys, particularly in the reddened Galactic plane \citep{ivezic2019,frostig2026, gattini, prime, cryoscope}. The Roman Galactic Plane Survey will add deep, resolved infrared imaging and repeated observations of selected fields \citep{sanderson2024}. These data should uncover recurrent novae missed by both historical searches and single-eruption classifications. \obj\ shows that other missing Galactic recurrent novae may already have multiple eruptions recorded in survey archives, waiting to be recognized. If the 9.3-yr interval repeats, \obj\ will erupt again around 2035.

\begin{acknowledgments}

D.F.'s contribution to this material is based upon work supported by the National Science Foundation under Award No.\ AST-2401779. This research award is partially funded by a generous gift of Charles Simonyi to the NSF Division of Astronomical Sciences. The award is made in recognition of significant contributions to Rubin Observatory's Legacy Survey of Space and Time. L.C. is grateful for support from NASA grants 80NSSC23K0497, 80NSSC25K7334, and 80NSSC26K0601. We acknowledge the support of the National Aeronautics and Space Administration for WISE data analysis through ADAP grant number 80NSSC24K0663. V.K. was supported by NASA through the NASA Hubble Fellowship grant \#HST-HF2-51578.001-A awarded by the Space Telescope Science Institute, which is operated by the Association of Universities for Research in Astronomy, Inc., for NASA, under contract NAS5-26555.

The authors were Astronomers observing with the Infrared Telescope Facility, which is operated by the University of Hawaii under contract 80HQTR24DA010 with the National Aeronautics and Space Administration.

Observations reported here were obtained at the MMT Observatory, a joint facility of the Smithsonian Institution and the University of Arizona. Observations reported here were also obtained at the Fred Lawrence Whipple Observatory, Smithsonian Institution. This paper uses data products produced by the OIR Telescope Data Center, supported by the Smithsonian Astrophysical Observatory.

WINTER's construction is made possible by the National Science Foundation under MRI grant number AST-1828470 with early operations supported by AST-2206731. Significant support for WINTER also comes from the California Institute of Technology, the Caltech Optical Observatories, the Bruno Rossi Fund of the MIT Kavli Institute for Astrophysics and Space Research, the David and Lucille Packard Foundation, and the MIT Department of Physics and School of Science. Development of MIRAGE is supported by the Mt Cuba Astronomical Foundation.

Based on observations obtained with the Samuel Oschin Telescope 48-inch and the 60-inch Telescope at the Palomar Observatory as part of the Zwicky Transient Facility project. ZTF is supported by the National Science Foundation under Grants No.\ AST-1440341, AST-2034437, and currently Award \#2407588. ZTF receives additional funding from the ZTF partnership. Current members include Caltech, USA; Caltech/IPAC, USA; University of Maryland, USA; University of California, Berkeley, USA; Cornell University, USA; Drexel University, USA; University of North Carolina at Chapel Hill, USA; Institute of Science and Technology, Austria; National Central University, Taiwan; German Center for Astrophysics, Germany; and OKC, University of Stockholm, Sweden. Operations are conducted by Caltech's Optical Observatory (COO), Caltech/IPAC, and the University of Washington at Seattle, USA. The ZTF forced-photometry service was funded under the Heising-Simons Foundation grant \#12540303 (PI: Graham).

We thank Las Cumbres Observatory and its staff for their continued support of ASAS-SN. ASAS-SN is funded in part by the Gordon and Betty Moore Foundation through grants GBMF5490 and GBMF10501, and by the Alfred P. Sloan Foundation through grant G-2021-14192.

This work has made use of data from the Asteroid Terrestrial-impact Last Alert System (ATLAS) project. The ATLAS project is primarily funded to search for near earth asteroids through NASA grants NN12AR55G, 80NSSC18K0284, and 80NSSC18K1575; byproducts of the NEO search include images and catalogs from the survey area. This work was partially funded by Kepler/K2 grant J1944/80NSSC19K0112 and HST GO-15889, and STFC grants ST/T000198/1 and ST/S006109/1. The ATLAS science products have been made possible through the contributions of the University of Hawaii Institute for Astronomy, the Queen's University Belfast, the Space Telescope Science Institute, the South African Astronomical Observatory, and The Millennium Institute of Astrophysics (MAS), Chile.

We gratefully acknowledge the contributions of the AAVSO observer community, whose photometric data and metadata resources were used in this study and made available through the AAVSO's scientific archives.

This publication makes use of data products from the Wide-field Infrared Survey Explorer, which is a joint project of the University of California, Los Angeles, and the Jet Propulsion Laboratory/California Institute of Technology, and from the Near-Earth Object Wide-field Infrared Survey Explorer (NEOWISE), which is a joint project of the Jet Propulsion Laboratory/California Institute of Technology and the University of California, Los Angeles, both funded by the National Aeronautics and Space Administration. This publication makes use of data products from the Two Micron All Sky Survey, which is a joint project of the University of Massachusetts and the Infrared Processing and Analysis Center/California Institute of Technology, funded by the National Aeronautics and Space Administration and the National Science Foundation.

Based on data products from observations made with ESO Telescopes at the La Silla Paranal Observatory under programme ID 177.D-3023, as part of the VST Photometric H$\alpha$ Survey of the Southern Galactic Plane and Bulge (VPHAS+, \url{www.vphas.eu}).

The Pan-STARRS1 Surveys (PS1) and the PS1 public science archive have been made possible through contributions by the Institute for Astronomy, the University of Hawaii, the Pan-STARRS Project Office, the Max-Planck Society and its participating institutes, the Max Planck Institute for Astronomy, Heidelberg and the Max Planck Institute for Extraterrestrial Physics, Garching, The Johns Hopkins University, Durham University, the University of Edinburgh, the Queen's University Belfast, the Harvard-Smithsonian Center for Astrophysics, the Las Cumbres Observatory Global Telescope Network Incorporated, the National Central University of Taiwan, the Space Telescope Science Institute, the National Aeronautics and Space Administration under Grant No.\ NNX08AR22G issued through the Planetary Science Division of the NASA Science Mission Directorate, the National Science Foundation Grant No.\ AST-1238877, the University of Maryland, Eotvos Lorand University (ELTE), the Los Alamos National Laboratory, and the Gordon and Betty Moore Foundation. The Pan-STARRS1 data presented in this paper were obtained from the Mikulski Archive for Space Telescopes (MAST) at the Space Telescope Science Institute. STScI is operated by the Association of Universities for Research in Astronomy, Inc., under NASA contract NAS5-26555.

UKIRT is owned by the University of Hawaii (UH) and operated by the UH Institute for Astronomy. When the UKIDSS data used here were obtained, UKIRT was operated by the Joint Astronomy Centre on behalf of the Science and Technology Facilities Council of the U.K. This paper makes use of data obtained as part of the IGAPS merger of the IPHAS and UVEX surveys (\url{www.igapsimages.org}) carried out at the Isaac Newton Telescope. This research has made use of data obtained from the SuperCOSMOS Science Archive, prepared and hosted by the Wide Field Astronomy Unit, Institute for Astronomy, University of Edinburgh, which is funded by the UK Science and Technology Facilities Council. This work has made use of data provided by Digital Access to a Sky Century @ Harvard (DASCH), which has been partially supported by NSF grants AST-0407380, AST-0909073, and AST-1313370.

This work has made use of data from the European Space Agency (ESA) mission
{\it Gaia} (\url{https://www.cosmos.esa.int/gaia}), processed by the {\it Gaia}
Data Processing and Analysis Consortium (DPAC,
\url{https://www.cosmos.esa.int/web/gaia/dpac/consortium}). Funding for the DPAC
has been provided by national institutions, in particular the institutions
participating in the {\it Gaia} Multilateral Agreement.

We acknowledge the use of spectroscopic observations from the ARAS Eruptive Stars Programme and the ARAS Database \citep{teyssier2019}. We thank the observer who contributed these observations to the programme, C.~Buil.

This research has made use of the NASA/IPAC Infrared Science Archive, which is funded by the National Aeronautics and Space Administration and operated by the California Institute of Technology; the SIMBAD database and the VizieR catalogue access tool, CDS, Strasbourg, France; and NASA's Astrophysics Data System.

The authors used Claude (Anthropic) and ChatGPT (OpenAI) for assistance with figure generation and editing of the text. The authors reviewed and verified all content presented in this paper. 

\end{acknowledgments}

\facilities{PO:1.2m (ZTF), WINTER, MIRAGE, ATLAS, AAVSO, ASAS-SN, WISE, NEOWISE, IRTF (SpeX), MMT (Binospec, MMIRS), FLWO:1.5m (FAST), VST (OmegaCAM), PS1, UKIRT (WFCAM), ING:Newton, UKST, CTIO:2MASS, FLWO:2MASS, Gaia, IRSA}

\software{astropy, numpy, matplotlib, scipy, pandas, astroquery, photutils, PypeIt, pyspextool, mirar, dust\_extinction, dustmaps, PyNeb, daschlab, reproject, GaiaXPy}

\bibliography{bib}{}
\bibliographystyle{aasjournal}

\end{document}